\pdfoutput=1
\documentclass[11pt,a4paper]{article}

\usepackage[T1]{fontenc}
\usepackage[utf8]{inputenc}
\usepackage[british]{babel}
\usepackage{lmodern}
\usepackage[margin=2.5cm]{geometry}
\usepackage{microtype}
\usepackage{amsmath,amssymb}
\usepackage{array}
\usepackage{booktabs}
\usepackage[font=small,labelfont=bf,labelsep=period]{caption}
\usepackage{enumitem}
\usepackage{authblk}
\usepackage[numbers,sort&compress]{natbib}
\usepackage{xurl}
\usepackage[hidelinks]{hyperref}

\hypersetup{
  pdftitle={Inference beyond Model Classes: Actuarial Workflows under the EU AI Act},
  pdfauthor={Simon Hatzesberger, Maximilian Poretschkin, Anja B. Schmiedt},
  pdfkeywords={Artificial Intelligence Act; Actuarial modelling workflows; Inferential capability}
}

\newcommand{\doi}[1]{\href{https://doi.org/#1}{\nolinkurl{https://doi.org/#1}}}
\providecommand{\natexlab}[1]{}
\renewcommand{\natexlab}[1]{}

\makeatletter\renewcommand{\@seccntformat}[1]{\csname the#1\endcsname.\quad}\makeatother

\newcolumntype{L}[1]{>{\raggedright\arraybackslash}p{#1}}

\title{Inference beyond Model Classes:\\ Actuarial Workflows under the EU AI Act}

\author[1]{Simon Hatzesberger}
\author[2]{Maximilian Poretschkin}
\author[3,*]{Anja B. Schmiedt}
\affil[1]{Actuarial and Insurance Services, Deloitte, Munich, Germany}
\affil[2]{Fraunhofer Institute for Intelligent Analysis and Information Systems (IAIS), University of Bonn, Lamarr Institute for Machine Learning and Artificial Intelligence, Sankt Augustin, Bonn, Germany}
\affil[3]{Faculty of Computer Science and Mathematics, OTH Regensburg University of Applied Sciences, Regensburg, Germany}
\affil[*]{Corresponding author: Anja B. Schmiedt; Email: \href{mailto:anja.schmiedt@oth-regensburg.de}{\nolinkurl{anja.schmiedt@oth-regensburg.de}}}

\date{December 2026}

\begin{document}

\maketitle

\begin{abstract}
\noindent The EU AI Act's definition of an artificial intelligence (AI) system raises questions across sectors about the regulatory treatment of established statistical methods. Actuarial modelling provides a particularly instructive setting in which to examine these questions, given recent proposals to clarify the regulatory status of generalised linear models (GLMs) and generalised additive models in insurance. Building on a staged framework of inferential capabilities, we examine actuarial workflows that share a GLM as their final estimator but differ in how input transformations, model structures, and representations are obtained. Illustrations from motor and health insurance show that the same model class can result from workflows with different inference levels. Across these workflows, data serve different functions, ranging from parameter estimation to selection and structural or representational construction; neither the final estimator nor predictive performance alone reveals these differences. While the framework does not determine whether a system is legally classified as AI or high-risk AI, our findings suggest that workflow-based criteria could complement model-class distinctions in regulatory clarification.

\medskip
\noindent\textbf{Keywords:} Artificial Intelligence Act; Actuarial modelling workflows; Inferential capability
\end{abstract}

\section{Introduction}\label{sec:introduction}

The European Union Artificial Intelligence Act (EU AI Act) \cite{AIAct2024} establishes a regulatory framework for artificial intelligence, with extensive obligations for high-risk systems. For actuaries, its scope raises a fundamental question. Annex~III, point~5(c), lists AI systems for risk assessment and pricing concerning natural persons in life and health insurance as high-risk. Before determining which requirements apply, however, it must first be established whether a system qualifies as an AI system under Article~3(1). Its intended use alone does not resolve this question.

The difficulty lies in the capability to infer, which the AI Act identifies as a key distinguishing feature of AI systems. Neither the Act nor the European Commission's guidelines \cite{ECDefGuidelines2025} fully resolve what degree or form of inference suffices. This leaves a grey area for classical statistical methods: estimating a model involves statistical inference, but whether this constitutes sufficient inference capability under the Act requires examination. Ebers argues that the definition may extend to almost all software systems, since it sets no threshold for autonomy and does not require adaptiveness \cite[Sect.~III.6]{Ebers2025}. For actuaries, this uncertainty concerns familiar tools, including generalised linear models (GLMs), generalised additive models (GAMs), and survival models. A report by the Actuarial Data Science Committee of the German Association of Actuaries (DAV) discusses the implications of the AI Act for actuarial practice \cite{DAVErgebnisbericht2025}.

Recent interventions by the European Insurance and Occupational Pensions Authority (EIOPA) \cite{EIOPALetter2026,EIOPAAnnex2026,EIOPAFurtherLetter2026}, the DAV \cite{DAVPosition2026}, and the Actuarial Association of Europe (AAE) \cite{AAEResponse2026,AAENote2026} seek to keep systems based on established statistical methods, such as logistic regression and GLMs, outside the high-risk regime. They pursue two routes: excluding specified systems from the high-risk category or clarifying that they fall outside the AI system definition altogether. These proposals emphasise professional specification, transparency, and human oversight.

Although the question of how to distinguish established statistical methods from AI systems arises across sectors, actuarial modelling provides a particularly instructive setting in which to examine it. The long-standing use of statistical models in insurance, their integration with modern machine learning techniques, and the explicit inclusion of certain insurance applications in Annex~III make the practical implications of this distinction especially apparent. Moreover, the recent proposals for regulatory clarification in the insurance sector offer a concrete opportunity to examine the extent to which model classes provide a suitable basis for drawing regulatory boundaries.

This article draws on the framework introduced by Poretschkin and Naeven \cite{Poretschkin2026}, which distinguishes levels of inferential capability and illustrates them through credit-scoring workflows. Its workflow perspective offers a way to refine the proposed boundaries: the properties invoked in these statements depend on how a model is developed and cannot be established from its class alone. The same GLM form can result from an actuary specifying every structural element or from an algorithm selecting variables and interactions from data. We recognise the concern underlying these statements: established actuarial practice should not be brought within the high-risk regime without a clear and appropriate basis. However, distinctions drawn primarily around named methods may not fully achieve this aim, because workflows using the same model class can differ materially in their inference capabilities. We therefore suggest refining these proposals by considering how modelling decisions are made, alongside the methods employed. This perspective is organised as follows: Section~\ref{sec:framework} gives a brief review of the framework set out by Poretschkin and Naeven \cite{Poretschkin2026}, Section~\ref{sec:examples} presents several GLM workflows with varying inferential capabilities, and Section~\ref{sec:implications} discusses the main implications.

\section{Inference as a property of the workflow}\label{sec:framework}

In the following, we briefly summarise the framework that stages the inferential capabilities as introduced by Poretschkin and Naeven \cite{Poretschkin2026}. It formulates five levels of inferential capability (see Table~\ref{tab:framework}) that measure to what extent the input-output mapping of a data-driven system has been shaped by data. At \textbf{Level~0} the mapping is fixed ex ante. At \textbf{Level~1} the structure is fixed, and data determine parameter values within it (e.g.\ linear and logistic regression). At \textbf{Level~2} data select among predefined alternatives (e.g.\ stepwise selection). At \textbf{Level~3} data construct the structure (\textbf{3a}: e.g.\ decision trees, tree-based discretisation; \textbf{3b}: e.g.\ kernel methods). At \textbf{Level~4} data construct the representation itself. Level~0 is certainly not AI, Levels~3 and~4 have the capability to infer, and the status of Levels~1 and~2 is what the regulation leaves open.

\begin{table}[ht]
\centering
\caption{Staged framework of inference mechanisms that derive input-output mappings from data, adapted from Poretschkin and Naeven \cite{Poretschkin2026}.}\label{tab:framework}
\small
\begin{tabular}{@{}lL{3.3cm}L{4.6cm}L{5.4cm}@{}}
\toprule
\textbf{Level} & \textbf{Inference mechanism} & \textbf{Role of data} & \textbf{Examples} \\
\midrule
0  & Fixed mapping & No restriction or adaptation of structure by data & Hard-coded rules, fixed descriptive statistics \\\addlinespace[3pt]
1  & Parametric adaptation & Data determine parameter values within a fixed structure & Linear and logistic regression, $k$-means with fixed $k$ \\\addlinespace[3pt]
2  & Structural selection & Data select among predefined alternatives with fixed structure & Stepwise feature selection, $L_1$-regularised regression \\\addlinespace[3pt]
3a & Structural construction (explicit) & Data construct symbolic or combinatorial structure & Decision trees, rule learning, hierarchical clustering, tree-based discretisation \\\addlinespace[3pt]
3b & Structural construction (implicit) & Data induce relational or geometric structure & $k$-nearest neighbours, kernel support vector machines, kernel principal component analysis \\\addlinespace[3pt]
4  & Representational construction & Data induce the representational space itself & Deep neural networks, transformers, learned embeddings, autoencoders \\
\bottomrule
\end{tabular}
\end{table}

Two features of the framework matter here. First, it applies to the development workflow, whose level is that of its highest-level component: Poretschkin and Naeven \cite{Poretschkin2026} consider two credit scorecards that are both derived from the same dataset and are both based on logistic regression. One uses tree-binning for the features, resulting in Level~3a, whereas the same regression on manually banded features is Level~1. Second, human intervention can change the level: merging two adjacent data-derived bins preserves Level~3a, whereas replacing the split points wholesale with human-defined ones ``destroys the capability to infer'' \cite[Sect.~5.1]{Poretschkin2026}.

The correspondence with actuarial modelling is close: bands, factor set, interaction structure, and, for a GAM, smoothing basis are structural elements of the input-output mapping, and whether an actuary set them, a fit statistic chose them, or a tree constructed them on the target is exactly the question the framework asks and relates to the DAV's emphasis on professional prespecification \cite[Sect.~3]{DAVPosition2026}.

\section{One GLM class across inference levels: motor and health examples}\label{sec:examples}

To illustrate how workflows within one model class can span different inference levels, we predict annual claim frequency from the French motor insurance dataset freMTPL2freq \cite{CASdatasets}, preprocessed following Wüthrich and Merz \cite{Wuthrich2023}. As motor insurance is not listed in Annex~III, this example concerns only the capability to infer under Article~3(1) \cite{AIAct2024}.

Each workflow (WF) $w$ fits an unpenalised Poisson GLM with predicted claim count
\[
\widehat{\mu}_{iw}=e_i\exp\left\{\widehat{\beta}_{0w}+\widehat{\beta}_w^{\mathsf T}\,T_w(x_i)\right\}.
\]
Here, $e_i$ denotes exposure, $x_i$ the policy attributes, and $T_w$ the workflow-specific transformation of those attributes into GLM covariates. The estimated intercept and coefficient vector for workflow $w$ are denoted by $\widehat{\beta}_{0w}$ and $\widehat{\beta}_w$, respectively.

In WF1--WF3H (see Table~\ref{tab:motor}), five numerical or ordinal rating factors, namely vehicle power, vehicle age, driver age, bonus-malus, and log density, are discretised and entered as categorical factors. Vehicle brand, fuel type, and region enter as additional categorical covariates. This common specification allows us to vary how the band boundaries are determined: by a prespecified rule, a statistical selection criterion, a tree-based procedure, or independent actuarial judgment. WF4 additionally incorporates a learned representation. Thus, the workflows share the same final model class but differ in the data-driven procedures used to construct its covariates.

Using Table~\ref{tab:framework}, we assign the following levels:

\begin{description}[style=sameline,leftmargin=4.2em,labelwidth=3.7em,labelsep=0.5em,itemsep=3pt]
\item[WF1] Under a prespecified five-band rule, the boundaries are the training-sample quintiles, with duplicate boundaries removed. Their estimation uses the covariate distributions but not the claim outcomes. We therefore treat the workflow as parametric adaptation within a fixed structure \cite[Sect.~3.2.1]{Poretschkin2026}. \textbf{Level~1.}

\item[WF2] Training deciles give candidate boundaries $c_j$. In a Poisson regression on the indicators $\mathbf{1}\{x\ge c_j\}$, whose coefficients are jumps in log frequency, a cross-validated $L_1$ penalty sets small jumps to zero, merging adjacent bands \cite{Devriendt2021}. The retained bands are refitted without penalty. \textbf{Level~2.}

\item[WF3] For each variable to be banded, an exposure-weighted Poisson tree places splits where they most reduce the training deviance, with at most five leaves, each holding at least 5\% of training exposure (monotone for bonus-malus and density). Only the split points are kept, as for the tree-binned scorecard in Section~\ref{sec:framework}. \textbf{Level~3a.}

\item[WF3H] Fixed bands replace all of WF3's cuts: driver age 26/31/41/51 from the classes of Wüthrich and Merz \cite[Sect.~5.2.4]{Wuthrich2023}, the others (e.g.\ bonus-malus 51/60/76/101) set in advance without reference to WF3 or test results. Merging or approving WF3's bins would keep Level~3a \cite[Sect.~5.1]{Poretschkin2026}; full replacement mirrors the manually banded scorecard. \textbf{Level~1.}

\item[WF4] Following Blier-Wong and Kusmenko \cite[Sect.~5.3]{BlierWong2026}, WF1's covariates are augmented by a 256-dimensional text embedding generated from a template sentence describing each policy's rating factors and area class, without claims or exposure information. Although the embedding model is not retrained in this application, its representation was learned from data during pretraining. The embedding model is used unchanged, and all GLM coefficients are fitted jointly. \textbf{Level~4.}
\end{description}

\begin{table}[ht]
\centering
\caption{Motor insurance results for five Poisson GLM workflows on a random 20\% test set. Lower Poisson deviance and higher Gini indicate better predictive performance. The coefficient count refers to the final GLM.}\label{tab:motor}
\small
\begin{tabular}{@{}llcccr@{}}
\toprule
\textbf{Workflow} & \textbf{Covariate construction} & \textbf{Level} & \textbf{Poisson dev.} & \textbf{Gini} & \textbf{GLM coeff.} \\
\midrule
\textbf{WF1}  & Training quantiles              & 1  & 0.46051 & 0.2746 & 51 \\\addlinespace[2pt]
\textbf{WF2}  & Boundaries selected by $L_1$    & 2  & 0.45768 & 0.2900 & 63 \\\addlinespace[2pt]
\textbf{WF3}  & Boundaries constructed by trees & 3a & 0.45711 & 0.2928 & 53 \\\addlinespace[2pt]
\textbf{WF3H} & Independently specified bands   & 1  & 0.45651 & 0.2899 & 53 \\\addlinespace[2pt]
\textbf{WF4}  & WF1 covariates + embeddings     & 4  & 0.45417 & 0.2972 & 307 \\
\bottomrule
\end{tabular}
\end{table}

Table~\ref{tab:motor} shows that neither predictive performance nor the final model class reveals how the covariates were constructed: the two Level~1 workflows have the highest (WF1) and second lowest (WF3H) deviance. The results are descriptive rather than a controlled performance comparison, as they are based on a single train-test split and WF4 uses additional area-class information and substantially more coefficients. A GLM endpoint alone therefore does not establish eligibility for EIOPA's proposed exception for systems ``relying solely on'' GLMs or GAMs \cite[p.~6]{EIOPALetter2026}. EIOPA excludes hybrids involving machine learning from its assessment \cite[p.~2, fn.~7]{EIOPAAnnex2026}; WF4 is clearly such a hybrid, whereas the classification of WF3 illustrates the need for a workflow-based criterion.

A separate health-pricing example provides the use context in Annex~III, point~5(c) \cite{AIAct2024}. The companion notebook, available from the repository referenced in the data and code availability statement, applies the same five workflow types to Spanish individual health policies in 2019 \cite{SpanishHealthV4}, with an unpenalised log-link Tweedie GLM of fixed power 1.5 for annual claim costs per unit exposure and a policy-grouped train-test split. Its WF4 appends to WF1's covariates a four-dimensional representation learned by a small neural network on the training data. Again, the scores do not reveal the levels: WF2, WF3, and WF4 (Levels~2--4) reach almost the same test deviance. The use context alone does not establish that every workflow is a high-risk AI system.

\section{Implications for regulatory clarification}\label{sec:implications}

Our examples illustrate that the final model class alone does not determine the inferential capabilities of a data-driven system. Although all five workflows result in a GLM, they differ in how the underlying model structure is obtained. While WF1 and WF3H rely on predefined transformation rules or independently specified boundaries, WF2 selects among predefined alternatives, WF3 constructs boundaries from data, and WF4 incorporates learned representations. These differences cannot be reliably inferred from the final model class or its predictive performance alone. Consequently, assessing the capability to infer requires considering the development workflow rather than solely the statistical method used for the final estimation.

This observation is relevant to the proposals by EIOPA, DAV, and AAE. Their common concern is that established actuarial methods should not be subject to additional regulatory requirements without sufficient justification. EIOPA already limits its proposed exclusion to systems relying solely on GLMs or GAMs under human supervision and explicitly excludes hybrid models from its assessment \cite[p.~2, including fn.~7]{EIOPAAnnex2026}. Similarly, the DAV emphasises professional prespecification of the model structure \cite[Sect.~3]{DAVPosition2026}, while the AAE acknowledges the relevance of engineered inputs and upstream machine learning \cite[p.~3]{AAENote2026}. Our examples support these distinctions and illustrate how a systematic assessment of the development workflow could help clarify their practical application.

We therefore suggest that the ongoing regulatory discussion could benefit from considering whether an explicit workflow-based criterion might complement distinctions based on model classes. Such a criterion could distinguish between predefined modelling rules, data-driven selection among predefined alternatives, and the construction of model components or representations from data. In actuarial applications, this would involve examining how explanatory variables, transformations, and model structures are determined, including any upstream learning procedures. Human review and approval remain relevant, but do not necessarily change the inferential capabilities involved in constructing these components.

The staged framework provides a basis for discussing these distinctions but does not itself establish the legal classification of a system. In particular, the regulatory status of systems at Levels~1 and~2 (see Section~\ref{sec:framework}) remains unresolved, and determining whether a system qualifies as AI under Article~3(1) is distinct from assessing its high-risk status under Article~6 and Annex~III \cite{AIAct2024}. Nevertheless, considering the development workflow alongside the final model class could contribute to a more consistent and transparent regulatory interpretation. Further discussion of a workflow-based criterion could help clarify these boundaries while preserving the appropriate treatment of established actuarial methods. While our analysis focuses on actuarial applications, the underlying question extends to other domains in which established statistical models are combined with data-driven procedures for selecting or constructing model components. The distinctions illustrated in this perspective may therefore also inform regulatory discussions beyond the insurance sector.

\section*{Declarations}

\subsection*{Funding}
The work of M.P. was supported by the Ministry of Economic Affairs, Industry, Climate Action and Energy of the State of North Rhine-Westphalia as part of the flagship project ZERTIFIZIERTE KI.

\subsection*{Competing interests}
A.B.S. and S.H. are members of the Actuarial Data Science/AI Committee of the German Association of Actuaries (DAV). S.H. is also a member of the Artificial Intelligence and Data Science Working Group of the Actuarial Association of Europe (AAE). The views expressed in this perspective are those of the authors; they do not represent an official position of the DAV or the AAE and do not necessarily reflect the views of the authors' employers.

The authors declare no other competing interests relevant to this article.

\subsection*{Data and code availability}
The analysis uses the freMTPL2freq dataset from the CASdatasets package \cite{CASdatasets}, version 1.2-0 (data revision of 17 September 2024), and version~4 of the Spanish health insurance portfolio dataset \cite{SpanishHealthV4}. The code is available at \url{https://github.com/simonhatzesberger/inference-beyond-model-classes}.

\subsection*{Use of AI tools}
During the preparation of this manuscript, the authors used Claude Code (Anthropic) and ChatGPT (OpenAI) between September and December 2026 to assist with programming the numerical examples, language editing, checking and formatting. All ideas, methodological decisions, interpretations and conclusions are the authors' own. The authors reviewed and edited AI-assisted output and take full responsibility for the content, accuracy, integrity and originality of this perspective.

\bibliographystyle{unsrtnat}
\bibliography{references}

\begin{thebibliography}{16}
\providecommand{\natexlab}[1]{#1}
\providecommand{\url}[1]{\texttt{#1}}
\expandafter\ifx\csname urlstyle\endcsname\relax
  \providecommand{\doi}[1]{doi: #1}\else
  \providecommand{\doi}{doi: \begingroup \urlstyle{rm}\Url}\fi

\bibitem[{European Parliament and Council of the European
  Union}(2024)]{AIAct2024}
{European Parliament and Council of the European Union}.
\newblock {Regulation (EU) 2024/1689 of the European Parliament and of the
  Council of 13 June 2024 laying down harmonised rules on artificial
  intelligence and amending Regulations (EC) No~300/2008, (EU) No~167/2013,
  (EU) No~168/2013, (EU) 2018/858, (EU) 2018/1139 and (EU) 2019/2144 and
  Directives 2014/90/EU, (EU) 2016/797 and (EU) 2020/1828 (Artificial
  Intelligence Act)}.
\newblock OJ L, 2024/1689, 12 July 2024.
\newblock \url{https://eur-lex.europa.eu/eli/reg/2024/1689/oj}.

\bibitem[{European Commission}(2025)]{ECDefGuidelines2025}
{European Commission}.
\newblock {Commission Guidelines} on the definition of an artificial
  intelligence system established by {Regulation (EU) 2024/1689 (AI Act)}.
\newblock Communication from the Commission, C(2025) 5053 final, 29 July 2025.
\newblock
  \url{https://ai-act-service-desk.ec.europa.eu/sites/default/files/2026-01/guide-definition_en.pdf},
  accessed 17 December 2026.

\bibitem[Ebers(2025)]{Ebers2025}
Martin Ebers.
\newblock Truly risk-based regulation of artificial intelligence: {How} to
  implement the {EU}'s {AI Act}.
\newblock \emph{European Journal of Risk Regulation}, 16\penalty0 (2):\penalty0
  684--703, 2025.
\newblock \doi{10.1017/err.2024.78}.

\bibitem[{Deutsche Aktuarvereinigung e.\,V. (DAV), Ausschuss Actuarial Data
  Science}(2025)]{DAVErgebnisbericht2025}
{Deutsche Aktuarvereinigung e.\,V. (DAV), Ausschuss Actuarial Data Science}.
\newblock {Der Artificial Intelligence Act im aktuariellen Kontext} [{The
  Artificial Intelligence Act} in an actuarial context].
\newblock Ergebnisbericht (in German), 11 March 2025.
\newblock
  \url{https://aktuar.de/content/PDF/Fachwissen/2025-03-11_DAV_EB_AI_Act_im_aktuariellen_Kontext.pdf},
  accessed 17 December 2026.

\bibitem[{European Insurance and Occupational Pensions Authority
  (EIOPA)}(2026{\natexlab{a}})]{EIOPALetter2026}
{European Insurance and Occupational Pensions Authority (EIOPA)}.
\newblock Letter to {EU} institutions on the {AI Act} and {EU} insurance
  legislation: {Proposal} for clarifying the application of the {AI Act}.
\newblock Letter of the Chairperson, EIOPA-26/323, 13 April 2026{\natexlab{a}}.
\newblock
  \url{https://www.eiopa.europa.eu/publications/letter-eu-institutions-ai-act-and-eu-insurance-legislation-proposal-clarifying-application-ai-act_en},
  accessed 17 December 2026.

\bibitem[{European Insurance and Occupational Pensions Authority
  (EIOPA)}(2026{\natexlab{b}})]{EIOPAAnnex2026}
{European Insurance and Occupational Pensions Authority (EIOPA)}.
\newblock Technical annex on the exclusion of {GLMs} and {GAMs} from the {AI
  Act} high-risk classification -- {EIOPA's} further input.
\newblock EIOPA-BoS-26-348, 30 April 2026{\natexlab{b}}.
\newblock
  \url{https://www.eiopa.europa.eu/publications/letter-and-technical-annex-exclusion-glms-and-gams-ai-act-high-risk-classification_en},
  accessed 17 December 2026.

\bibitem[{European Insurance and Occupational Pensions Authority
  (EIOPA)}(2026{\natexlab{c}})]{EIOPAFurtherLetter2026}
{European Insurance and Occupational Pensions Authority (EIOPA)}.
\newblock Exclusion of {GLMs} and {GAMs} from the {AI Act} high-risk
  classification -- {EIOPA's} further input.
\newblock Letter of the Chairperson to the European Commission, 10 July
  2026{\natexlab{c}}.
\newblock
  \url{https://www.eiopa.europa.eu/publications/letter-and-technical-annex-exclusion-glms-and-gams-ai-act-high-risk-classification_en},
  accessed 17 December 2026.

\bibitem[{Deutsche Aktuarvereinigung e.\,V. (DAV)}(2026)]{DAVPosition2026}
{Deutsche Aktuarvereinigung e.\,V. (DAV)}.
\newblock {DAV} calls for legal clarification: {Classical} statistical methods
  should be distinguished from {AI} systems under the {AI Act}.
\newblock Position and Statement, 8 June 2026.
\newblock
  \url{https://aktuar.de/en/newsroom/detail/the-dav-advocates-for-a-legal-clarification-in-the-ai-act-to-distinguish-classical-statistical-methods-from-the-ai-definition/},
  accessed 17 December 2026.

\bibitem[{Actuarial Association of Europe (AAE)}(2026)]{AAEResponse2026}
{Actuarial Association of Europe (AAE)}.
\newblock Response to the {European Commission's} targeted consultation on the
  draft guidelines for the classification of high-risk artificial intelligence
  systems.
\newblock Consultation response, 14 July 2026.
\newblock
  \url{https://actuary.eu/wp-content/uploads/2026/07/AAE_Response_EC_HighRiskAI_Contributioned33e286-b7e4-4b3c-bb2b-f8fe72723c39.pdf},
  accessed 17 December 2026.

\bibitem[{Actuarial Association of Europe (AAE), Artificial Intelligence and
  Data Science Working Group}(2026)]{AAENote2026}
{Actuarial Association of Europe (AAE), Artificial Intelligence and Data
  Science Working Group}.
\newblock The {AI Act} and traditional actuarial models: {A} fundamental rights
  perspective.
\newblock Note, 9 September 2026.
\newblock
  \url{https://actuary.eu/wp-content/uploads/2026/09/260909_AAE_Note_AI_Office_Fundamental_Rights_FINAL.pdf},
  accessed 17 December 2026.

\bibitem[Poretschkin and Naeven(2026)]{Poretschkin2026}
Maximilian Poretschkin and Tabea Naeven.
\newblock When do data-driven systems exhibit the capability to infer?
\newblock arXiv:2606.11769 [cs.AI], 2026.
\newblock Accepted and to appear in the proceedings of the International
  Conference on Artificial Intelligence and Law (ICAIL 2026).
  \doi{10.48550/arXiv.2606.11769}. Code at
  \url{https://github.com/fraunhofer-iais/inference-framework-credit-scorecards}.

\bibitem[Dutang and Charpentier(2024)]{CASdatasets}
Christophe Dutang and Arthur Charpentier.
\newblock {CASdatasets}: {Insurance} datasets.
\newblock R package version 1.2-0, 2024.
\newblock \doi{10.57745/P0KHAG}.

\bibitem[W{\"u}thrich and Merz(2023)]{Wuthrich2023}
Mario~V. W{\"u}thrich and Michael Merz.
\newblock \emph{Statistical Foundations of Actuarial Learning and its
  Applications}.
\newblock Springer, Cham, 2023.
\newblock \doi{10.1007/978-3-031-12409-9}.

\bibitem[Devriendt et~al.(2021)Devriendt, Antonio, Reynkens, and
  Verbelen]{Devriendt2021}
Sander Devriendt, Katrien Antonio, Tom Reynkens, and Roel Verbelen.
\newblock Sparse regression with multi-type regularized feature modeling.
\newblock \emph{Insurance: Mathematics and Economics}, 96:\penalty0 248--261,
  2021.
\newblock \doi{10.1016/j.insmatheco.2020.11.010}.

\bibitem[Blier-Wong and Kusmenko(2026)]{BlierWong2026}
Christopher Blier-Wong and Derek Kusmenko.
\newblock Semantic insurance pricing with large language models.
\newblock arXiv:2606.29371 [stat.AP], 2026.
\newblock \doi{10.48550/arXiv.2606.29371}.

\bibitem[Lled{\'o} et~al.(2025)Lled{\'o}, Espinosa~Adamez, and
  Perez~Gimenez]{SpanishHealthV4}
Josep Lled{\'o}, Priscila Espinosa~Adamez, and Virgilio Perez~Gimenez.
\newblock Dataset of health insurance portfolio.
\newblock Mendeley Data, version 4, 2025.
\newblock \doi{10.17632/386vmj2tbk.4}.

\end{thebibliography}

\end{document}